\documentclass[letterpaper]{article}
\usepackage{spconf,amsmath,graphicx}
\usepackage{booktabs,tabularx,framed,textcomp,xcolor}
\usepackage{iftex}
\ifPDFTeX
  \usepackage[T1]{fontenc}
  \usepackage[utf8]{inputenc}
  \usepackage{CJKutf8}
  \newenvironment{chineseprompt}{\begin{CJK*}{UTF8}{gbsn}}{\end{CJK*}}
\else
  \usepackage{xeCJK}
  \setCJKmonofont{FandolFang-Regular.otf}
  
\fi

\usepackage[hidelinks]{hyperref}
\title{EduCS: A Mandarin-English Code-Switched Educational Corpus with IPA Annotations for Speech Generation}
\name{\parbox{\dimexpr\textwidth-2\tabcolsep\relax}{\centering\itshape
Chang Liu, Yuan-Jie Dong, Rui Song, Ya-Jun Hu, Lei Sun, Jian-Qing Gao}}
\address{iFLYTEK Research, Hefei, China}

\begin{document}
\ninept
\setcounter{topnumber}{1}
\maketitle

\begin{abstract}
This paper presents EduCS, a 1,456-hour Mandarin-English code-switched educational corpus for speech generation. To process long-form teaching recordings, we develop a pipeline that combines vocal extraction, speaker diarization, context-aware annotation with a multimodal large language model, and transcript filtering based on automatic speech recognition (ASR). The resulting transcripts preserve rich punctuation, actual spoken forms, and phonetic demonstrations using International Phonetic Alphabet (IPA) annotations. Moreover, we construct EduCS-eval and EduCS-eval-IPA to assess code-switched speech generation and IPA pronunciation accuracy, respectively. To evaluate EduCS, we fine-tune CosyVoice3 with discrete speech tokens and dots.tts-soar with continuous speech representations. Experimental results show improved code-switched intelligibility and naturalness on EduCS-eval. Under matched data duration and training budgets, fine-tuning on a subset of EduCS yields lower word error rates and higher naturalness preference than fine-tuning on TALCS. Besides, models fine-tuned on EduCS achieve substantially higher IPA pronunciation accuracy on EduCS-eval-IPA than the evaluated open-source TTS models that support English phoneme input.

\end{abstract}

\begin{keywords}
Speech synthesis, speech corpus, Mandarin-English code-switching, IPA annotations, educational speech

\end{keywords}

 \begin{figure*}[t]
\centering
\includegraphics[width=0.9\textwidth]{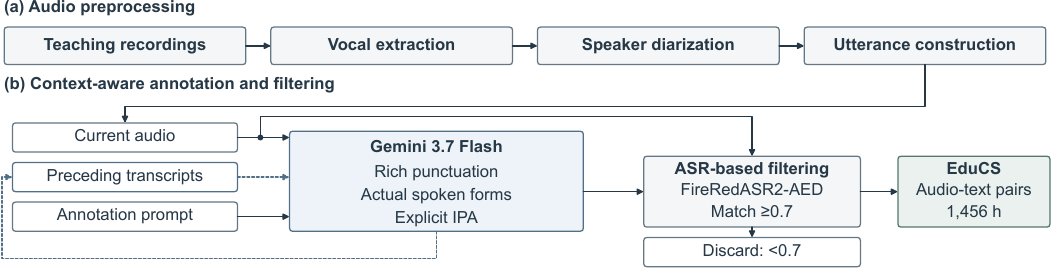}
\par\vspace{-0.4cm}
\caption{Overview of EduCS-Pipe. Dashed arrows indicate transcript context for subsequent utterances from the same recording. ASR-based filtering retains samples with a matching score of at least 0.7.}
\label{fig:educs_pipeline}
\par\vspace{-0.55cm}
\end{figure*}

\vspace{-0.25cm}
\section{Introduction}
\vspace{-0.2cm}
In recent years, large language model (LLM)-based text-to-speech (TTS) systems have substantially improved speech naturalness and intelligibility while enabling zero-shot voice cloning~\cite{wang2023neural,bytedance2024seed,du2025cosyvoice3}. Recent open systems, including Fish Audio S2~\cite{liao2026fishaudios2}, Qwen3-TTS~\cite{hu2026qwen3tts}, OmniVoice~\cite{zhu2026omnivoice}, VoxCPM2~\cite{zhou2026voxcpm2}, dots.tts~\cite{lian2026dotstts}, and FireRedTTS3~\cite{shen2026fireredtts3}, have improved multilingual speech generation. Training these systems requires large and diverse speech corpora. To obtain such data, WenetSpeech4TTS~\cite{ma2024wenetspeech4tts} and Emilia~\cite{he2025emilia} provide automatic pipelines for extracting TTS corpora from in-the-wild recordings. The resulting corpora have been widely used to train the above-mentioned open-source TTS models.

However, high-quality Mandarin-English code-switched (CS) training data remain limited. Collecting high-quality CS recordings remains costly and time-consuming~\cite{xu2025csllm}. CS-LLM~\cite{xu2025csllm} addresses this scarcity by concatenating words from monolingual corpora. Although useful for data augmentation, such concatenation does not directly capture the coarticulation and prosodic continuity of natural language switching. These properties are particularly important in bilingual tutoring, where Mandarin explanations, English example words, and phonetic demonstrations can occur within the same utterance. For example, a teacher may explain the word \emph{see} in Mandarin, demonstrate \texttt{/s/}, and then read the English word. Such demonstrations can be represented using the International Phonetic Alphabet (IPA)~\cite{ipa1999handbook}. Speech generation in this setting requires fluent language transitions, natural pauses and stress, and accurate pronunciation of the demonstrated sounds.

Recent TTS systems, such as CosyVoice3~\cite{du2025cosyvoice3} and OmniVoice~\cite{zhu2026omnivoice}, support phonetic input at inference by replacing English words with phonetic transcriptions during training. Such training associates phonetic inputs with word pronunciations. In teaching speech, however, isolated or repeated phonemes are also interleaved with spoken explanations. Our experiments also show that the evaluated open-source TTS models have limited pronunciation accuracy when generating such phonetic demonstrations.

Mandarin-English CS corpora, including CS-Dialogue~\cite{zhou2025csdialogue} and TALCS~\cite{li2022talcs}, have primarily been developed for ASR. TALCS contains approximately 587.5 hours of speech from online English lessons and is the closest existing resource to our target domain. However, its released transcripts provide limited punctuation coverage and no explicit IPA annotations for phonetic demonstrations. Obtaining such annotations through conventional ASR-based pipelines, such as Emilia-Pipe~\cite{he2025emilia}, is also challenging. These pipelines primarily recover lexical content, while processing each segment independently limits the context available to distinguish English words, letter-by-letter spelling, and phonetic demonstrations. In teaching speech, earlier explanations can help identify the term or sound being demonstrated in the current utterance. Transcripts also need to preserve punctuation and the actual spoken forms of numbers and expressions to reflect the phrasing and content of the original speech.

In this paper, we introduce \textbf{EduCS}, a 1,456-hour Mandarin-English code-switched educational corpus for speech generation. We select long-form teaching recordings from bilingual speakers with clear pronunciation and develop EduCS-Pipe to extract clean, single-speaker utterances. The pipeline combines vocal extraction, speaker diarization, context-aware annotation with a multimodal large language model, and ASR-based transcript filtering. The annotation stage uses the current audio and preceding transcripts to preserve rich punctuation and actual spoken forms and to annotate phonetic demonstrations with IPA. Moreover, we construct two evaluation sets to assess Mandarin-English language switching and the pronunciation of phonetic demonstrations. \textbf{EduCS-eval} contains 1,439 Mandarin-English CS test texts for evaluating synthesis intelligibility and naturalness. \textbf{EduCS-eval-IPA} contains 697 test texts with phonetic demonstrations for evaluating IPA pronunciation accuracy.

We validate EduCS using two open-source TTS architectures: CosyVoice3~\cite{du2025cosyvoice3} with discrete finite scalar quantization (FSQ) speech tokens and dots.tts-soar~\cite{lian2026dotstts} with continuous variational autoencoder (VAE) representations. We compare each original checkpoint with its counterpart fine-tuned on EduCS and use a duration-matched EduCS subset for comparison with TALCS under the same training budget. Experimental results show improved CS intelligibility and naturalness on EduCS-eval after EduCS fine-tuning. Besides, the duration-matched EduCS subset achieves lower word error rates and higher naturalness preference than TALCS for both architectures. Fine-tuning on EduCS also substantially improves IPA pronunciation accuracy on EduCS-eval-IPA compared with the evaluated open-source models that support English phoneme control. Audio demos, the corpus, evaluation sets, and models are available at \url{https://ryuclc.github.io/EduCS-demo/}.

\vspace{-0.25cm}
\section{The EduCS Processing Pipeline}
\vspace{-0.2cm}
Figure~\ref{fig:educs_pipeline} illustrates the construction of EduCS. EduCS-Pipe consists of three stages: audio preprocessing, context-aware annotation, and ASR-based transcript filtering.

\vspace{-0.25cm}
\subsection{Audio Preprocessing}
\vspace{-0.15cm}
We first select bilingual speakers with clear, accurate pronunciation from in-the-wild teaching videos and download their long-form recordings. We convert all recordings to mono WAV files at 24\,kHz before further processing. We then apply Mel-Band RoFormer~\cite{wang2024melroformer} to separate vocals from background sounds, using the publicly released \path{mel_band_roformer_vocals_becruily} checkpoint\footnote{\url{https://huggingface.co/becruily/mel-band-roformer-vocals}}.

Next, we use MOSS-Transcribe-Diarize~\cite{mosi2026transcribediarize} to process the extracted vocal tracks and obtain time-stamped segments with speaker labels. For each recording, we select the speaker with the longest cumulative speaking duration as the dominant speaker. We retain this speaker's segments and merge them in chronological order, limiting pauses between merged segments to at most 1\,s. The resulting single-speaker utterances have a target duration of 4--30\,s and are passed to the annotation stage.

\begin{figure*}[!t]
\centering
\includegraphics[width=0.9\textwidth]{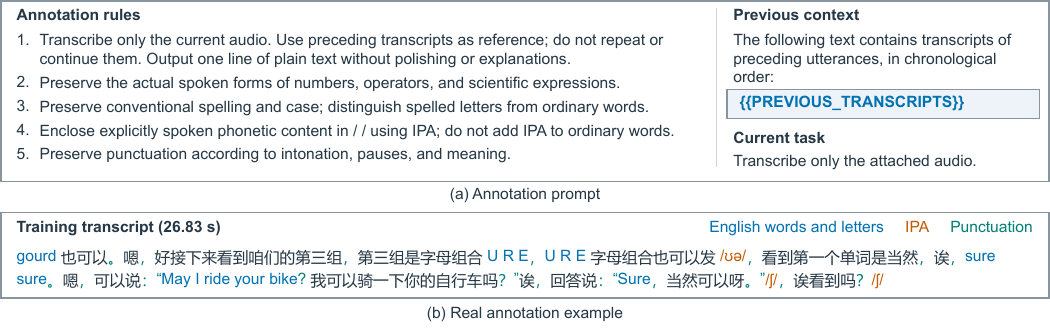}
\par\vspace{-0.45cm}
\caption{(a) Condensed annotation prompt. (b) A real EduCS training transcript. Colors distinguish English words and letters, IPA, and punctuation.}
\label{fig:annotation_prompt}
\par\vspace{-0.5cm}
\end{figure*}

\vspace{-0.25cm}
\subsection{Context-Aware Transcription with Rich Punctuation and IPA Annotation}
\vspace{-0.15cm}
We use Gemini 3.7 Flash\footnote{\url{https://deepmind.google/models/model-cards/gemini-3-7-flash/}} for context-aware transcription of the segmented utterances. In teaching recordings, preceding explanations can help distinguish English words, letter-by-letter spelling, and phonetic demonstrations in the current utterance. We therefore process utterances from each recording in chronological order and supply the completed transcripts of preceding utterances as context.

For each utterance, we submit its audio and the annotation prompt shown in Figure~\ref{fig:annotation_prompt}a. All completed transcripts from preceding utterances in the same recording are inserted in order into \texttt{\{\{PREVIOUS\_TRANSCRIPTS\}\}}. The first utterance uses a no-context marker.

\begin{table*}[t]
\centering
\vspace{-0.15cm}
\caption{Statistics of EduCS and TALCS. DNSMOS P.808 is reported as mean $\pm$ standard deviation. CS denotes Han--Latin co-occurrence after excluding IPA spans; IPA denotes utterances containing IPA spans.}
\label{tab:corpus_overview}
\footnotesize
\renewcommand{\arraystretch}{0.8}
\setlength{\tabcolsep}{5pt}
\begin{tabular*}{\textwidth}{@{\extracolsep{\fill}}lrrrrcrr@{}}
\toprule
Corpus & Utterances & Speakers & Hours & Mean dur. (s) & DNSMOS P.808 & CS (\%) & IPA (\%) \\
\midrule
EduCS & 306,055 & 21 & 1,456.65 & 17.13 & $3.701\pm0.256$ & 83.55 & 9.48 \\
TALCS & 350,000 & 265 & 555.93 & 5.72 & $3.238\pm0.344$ & 44.00 & 0.00 \\
\bottomrule
\end{tabular*}
\par\vspace{-0.35cm}
\end{table*}

\begin{figure*}[!t]
\centering
\includegraphics[width=0.9\textwidth]{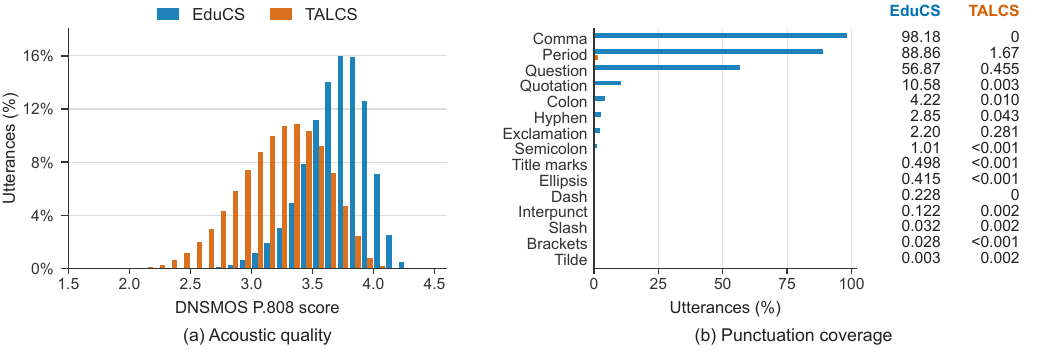}
\par\vspace{-0.45cm}
\caption{Comparison of EduCS and TALCS. (a) DNSMOS P.808 distributions, normalized within each corpus with a bin width of 0.1. (b) Coverage of punctuation and related symbols outside IPA spans, with percentages shown on the right.}
\label{fig:corpus_statistics}
\par\vspace{-0.55cm}
\end{figure*}

\textbf{Spoken forms and phonetic content.} Numbers retain their actual spoken forms. English words and names retain conventional spelling and case, while separately spoken letters are distinguished through capitalization or spaces. Phonetic demonstrations are represented using IPA enclosed in ASCII slashes.

\textbf{Punctuation.} The annotation preserves punctuation according to intonation, pauses, and meaning, representing sentence boundaries, questions, and the phrasing of explanations and examples. Figure~\ref{fig:annotation_prompt}b presents a real training transcript that combines Mandarin explanations, English words and sentences, letter-by-letter spelling, IPA demonstrations, and punctuation including quotation marks and colons.

\vspace{-0.25cm}
\subsection{ASR-Based Transcript Filtering}
\vspace{-0.15cm}
To reduce hallucinations introduced by the multimodal large language model during annotation, we independently transcribe each utterance using FireRedASR2-AED~\cite{xu2026fireredasr2s}. Before comparison, we remove IPA spans, punctuation, and spaces from both transcripts and normalize letter case. We compare the resulting character sequences using Python's \texttt{SequenceMatcher.\allowbreak ratio()}. For normalized Gemini and ASR transcripts $u$ and $v$, the matching score is
\begin{equation}
\setlength{\abovedisplayskip}{2pt}
\setlength{\belowdisplayskip}{2pt}
\setlength{\abovedisplayshortskip}{2pt}
\setlength{\belowdisplayshortskip}{2pt}
r(u,v)=\frac{2M}{|u|+|v|},
\label{eq:transcript_matching}
\end{equation}
where $|u|$ and $|v|$ are their character counts and $M$ is the total number of matched characters in the blocks found by \texttt{SequenceMatcher}. Samples with $r<0.7$ are discarded. For retained samples, we use the original Gemini transcripts, including punctuation and IPA annotations, for training.

\begin{table*}[t]
\centering
\vspace{-0.15cm}
\caption{Objective evaluation results: WER (\%, $\downarrow$) and SIM ($\uparrow$). Bold indicates the best result within each model family.}
\label{tab:wer_sim_results}
\footnotesize
\renewcommand{\arraystretch}{0.8}
\setlength{\tabcolsep}{5pt}
\begin{tabular*}{\textwidth}{@{\extracolsep{\fill}}lrrrrrr@{}}
\toprule
Model / fine-tuning data & \multicolumn{2}{c}{SeedTTS-zh} & \multicolumn{2}{c}{SeedTTS-en} & \multicolumn{2}{c}{EduCS-eval} \\
\cmidrule(lr){2-3}\cmidrule(lr){4-5}\cmidrule(l){6-7}
 & WER & SIM & WER & SIM & WER & SIM \\
\midrule
CosyVoice3 (Official) & 1.222 & \textbf{0.779} & \textbf{2.385} & \textbf{0.696} & 3.632 & \textbf{0.788} \\
\quad + TALCS & 1.435 & 0.771 & 3.715 & 0.642 & 3.333 & 0.780 \\
\quad + EduCS-sub & 1.145 & 0.771 & 2.754 & 0.642 & 2.604 & 0.777 \\
\quad + EduCS & \textbf{1.105} & 0.771 & 2.877 & 0.621 & \textbf{2.461} & 0.776 \\
\midrule
dots.tts-soar (Official) & \textbf{0.922} & \textbf{0.810} & \textbf{1.850} & \textbf{0.765} & 2.579 & \textbf{0.821} \\
\quad + TALCS & 1.865 & 0.768 & 4.313 & 0.656 & 2.842 & 0.782 \\
\quad + EduCS-sub & 1.021 & 0.784 & 2.257 & 0.678 & \textbf{2.431} & 0.784 \\
\quad + EduCS & 1.022 & 0.784 & 2.407 & 0.676 & 2.442 & 0.780 \\
\bottomrule
\end{tabular*}
\par\vspace{-0.6cm}
\end{table*}

\vspace{-0.25cm}
\section{The EduCS Corpus}
\vspace{-0.2cm}
This section presents the details of the resulting EduCS corpus. We compare it with TALCS, the most closely related corpus to our work. The comparison uses the complete EduCS corpus and the TALCS training split, hereafter referred to as EduCS and TALCS.

\vspace{-0.25cm}
\subsection{Corpus Overview and Acoustic Quality}
\vspace{-0.15cm}
Table~\ref{tab:corpus_overview} summarizes the corpora. EduCS contains 1,456.65\,h with 21 speakers; 99.98\% of utterances are 4--30\,s long (median 17.11\,s; maximum 37.47\,s). TALCS contains 555.93\,h with 265 filename-derived speakers; its mean utterance duration is 5.72\,s.

We evaluate acoustic quality using DNSMOS P.808~\cite{reddy2021dnsmos}. As shown in Figure~\ref{fig:corpus_statistics}a, the mean scores are $3.701\pm0.256$ for EduCS and $3.238\pm0.344$ for TALCS. The proportions below 3.0 are 1.18\% and 24.68\%, respectively.

\vspace{-0.25cm}
\subsection{Code-Switching and Text Annotations}
\vspace{-0.15cm}
\textbf{Language co-occurrence.} After excluding IPA spans, we count utterances containing both Han characters and ASCII Latin letters. As listed in Table~\ref{tab:corpus_overview}, EduCS contains 255,706 such utterances (83.55\%, 1,267.59\,h), while TALCS contains 153,994 (44.00\%, 293.56\,h). These utterances include spelled letters, names, and abbreviations. EduCS also contains monolingual teaching segments.

\textbf{Punctuation.} Figure~\ref{fig:corpus_statistics}b compares all 15 observed punctuation and related symbol categories. Chinese/English variants are grouped, and each category is counted once per utterance, excluding IPA spans and word-internal apostrophes. No commas are observed in the TALCS transcripts. Other punctuation marks are also sparse: periods and question marks occur in only 1.67\% and 0.455\% of TALCS utterances, respectively. In comparison, EduCS provides richer punctuation annotations, with commas, periods, and question marks appearing in 98.18\%, 88.86\%, and 56.87\% of its utterances, respectively. Other annotations include quotation marks (10.58\%), colons (4.22\%), exclamation marks (2.20\%), and semicolons (1.01\%).

\textbf{IPA.} EduCS contains 119,510 IPA spans in 29,029 utterances (9.48\%), totaling 148.31\,h including surrounding speech. No IPA annotations are found in TALCS.

\vspace{-0.25cm}
\subsection{Evaluation Sets}
\label{sec:educs_eval}
\vspace{-0.15cm}
To evaluate Mandarin-English code-switched speech generation, we construct EduCS-eval with 1,439 test texts, each containing Mandarin and English. EduCS-eval-IPA contains 697 texts with 1,252 IPA spans for evaluating the pronunciation accuracy of phonetic demonstrations.

Note that the test texts in both evaluation sets come from sources different from the EduCS training texts, with no exact or normalized whole-text matches against either training corpus. Reference audio is randomly selected from the Mandarin subset of Seed-TTS-Eval~\cite{bytedance2024seed}.

\vspace{-0.3cm}
\section{Experiments}
\vspace{-0.3cm}
To evaluate EduCS, we fine-tune two open-source TTS models: CosyVoice3~\cite{du2025cosyvoice3} with discrete FSQ speech tokens and dots.tts-soar~\cite{lian2026dotstts} with continuous VAE representations. Both models are pretrained on large-scale multilingual speech data~\cite{du2025cosyvoice3,lian2026dotstts}, including in-the-wild recordings that may contain code-switched speech. In particular, dots.tts incorporates public corpora such as Emilia in its training~\cite{lian2026dotstts}. We evaluate whether fine-tuning on EduCS can further improve Mandarin-English code-switched speech generation and IPA pronunciation accuracy.

\vspace{-0.25cm}
\subsection{Experimental Setup}
\vspace{-0.15cm}
For the duration-matched comparison with TALCS, we use a 555-hour subset of EduCS, denoted as EduCS-sub. We compare each original checkpoint (Official) with versions fine-tuned on TALCS, EduCS-sub, and EduCS. All parameters are updated for one epoch at a learning rate of $1\times10^{-5}$, with 0.5 hours of audio per batch. The EduCS-sub and TALCS experiments use matched data duration and training budgets, whereas fine-tuning on the complete EduCS corpus requires more training steps.

We evaluate the models on SeedTTS-zh/en, EduCS-eval, and a subset of EduCS-eval-IPA. For SeedTTS-zh/en and EduCS-eval, we compute word error rate (WER) and speaker similarity (SIM) following \href{https://github.com/BytedanceSpeech/seed-tts-eval}{Seed-TTS-Eval}~\cite{bytedance2024seed}, using FireRedASR2-AED~\cite{xu2026fireredasr2s} for ASR on EduCS-eval. WER is computed using Mandarin characters and English words as scoring units. SIM is calculated as the cosine similarity between the speaker embeddings of generated and reference speech. The embeddings are extracted using a speaker verification model fine-tuned on WavLM~\cite{chen2022speakerverification}. IPA pronunciation accuracy is assessed on the IPA subset through listening tests.

\vspace{-0.3cm}
\subsection{Intelligibility and Speaker Similarity}
\vspace{-0.15cm}
The objective evaluation results are presented in Table~\ref{tab:wer_sim_results}. On EduCS-eval, fine-tuning on EduCS or EduCS-sub reduces WER for both models compared with their original checkpoints. TALCS fine-tuning reduces WER for CosyVoice3 but increases it for dots.tts-soar. Under matched data duration and training budgets, EduCS-sub achieves lower WER than TALCS for both models. Using the complete EduCS corpus further reduces WER for CosyVoice3 compared with EduCS-sub, while dots.tts-soar achieves comparable WER when fine-tuned on either corpus. These results demonstrate the effectiveness of EduCS in improving the intelligibility of Mandarin-English code-switched speech.

Compared with the original checkpoints, fine-tuning on EduCS or EduCS-sub reduces WER on SeedTTS-zh for CosyVoice3 but increases it for dots.tts-soar. All fine-tuned models show higher WER on SeedTTS-en. TALCS fine-tuning increases WER on both test sets for both models, with consistently higher WER than EduCS-sub fine-tuning, indicating that EduCS-sub better preserves monolingual intelligibility under matched training conditions. Regarding speaker similarity, all fine-tuned models show lower SIM than their original checkpoints across the three test sets. One possible reason is that fine-tuning on a relatively small, domain-specific corpus may affect the models' general-purpose zero-shot synthesis performance.

\begin{figure}[t]
\centering
\includegraphics[width=0.9\linewidth]{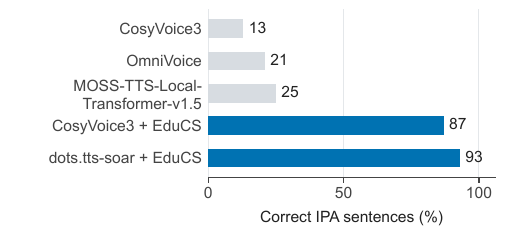}
\par\vspace{-0.4cm}
\caption{IPA sentence accuracy on 100 texts from EduCS-eval-IPA.}
\label{fig:ipa_accuracy}
\par\vspace{-0.6cm}
\end{figure}

\begin{figure}[t]
\centering
\includegraphics[width=0.9\linewidth]{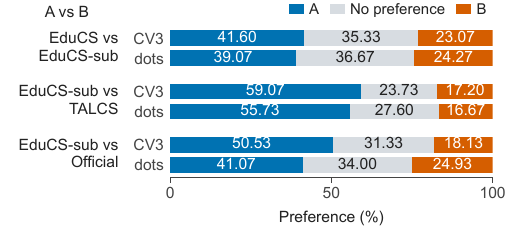}
\par\vspace{-0.5cm}
\caption{Naturalness preferences. CV3 and dots denote CosyVoice3 and dots.tts-soar.}
\label{fig:naturalness_preference}
\par\vspace{-0.6cm}
\end{figure}

\vspace{-0.25cm}
\subsection{Spoken IPA Accuracy}
\label{sec:ipa_experiment}
\vspace{-0.15cm}
We select three baselines with officially documented support for English phoneme input: the original CosyVoice3~\cite{du2025cosyvoice3}, OmniVoice~\cite{zhu2026omnivoice}, and MOSS-TTS-Local-Transformer-v1.5~\cite{gong2026mosstts}. We compare these models with CosyVoice3 and dots.tts-soar fine-tuned on EduCS. We evaluate a 100-text subset of EduCS-eval-IPA containing 179 IPA spans. All models are evaluated on the same test sentences. For the original CosyVoice3 and OmniVoice baselines, IPA annotations are converted to the CMU phoneme~\cite{cmudict} input formats specified by their respective official implementations; the other systems receive IPA inputs. A sentence is considered correct only if all its IPA content is pronounced correctly; the pronunciation of surrounding words and overall naturalness are ignored in scoring.

Figure~\ref{fig:ipa_accuracy} shows IPA sentence accuracies of 13\%--25\% for the three original models, compared with 87\% and 93\% for CosyVoice3 and dots.tts-soar fine-tuned on EduCS. CosyVoice3 improves by 74 percentage points. These results demonstrate the effectiveness of EduCS in improving the IPA pronunciation accuracy of TTS models.

\vspace{-0.3cm}
\subsection{Subjective Naturalness}
\vspace{-0.15cm}
To evaluate speech naturalness, we randomly selected 50 sentences from EduCS-eval. For each model and comparison, 15 listeners evaluated each pair of synthetic utterances and selected A, B, or no preference, giving 750 judgments per comparison. They judged overall naturalness, with particular attention to the fluency of language switching.

As shown in Figure~\ref{fig:naturalness_preference}, the EduCS-sub models are preferred over the TALCS models under matched data duration and training budgets, with preference rates of 59.07\% vs.\ 17.20\% for CosyVoice3 and 55.73\% vs.\ 16.67\% for dots.tts-soar. For both architectures, listeners also prefer the EduCS-sub models over the original models and the EduCS models over the EduCS-sub models. These results demonstrate the effectiveness of EduCS in improving the naturalness of Mandarin-English code-switched speech.

\raggedbottom
\vspace{-0.3cm}
\section{Conclusion}
\vspace{-0.3cm}
In this paper, we presented EduCS, a 1,456-hour Mandarin-English code-switched educational corpus with rich punctuation and IPA annotations for speech generation. We also constructed EduCS-eval and EduCS-eval-IPA to evaluate code-switched speech generation and IPA pronunciation accuracy. Experiments with CosyVoice3 and dots.tts-soar show improved code-switched intelligibility and IPA pronunciation accuracy. Under matched data duration and training budgets, fine-tuning on EduCS-sub achieves lower WER and higher naturalness preference than fine-tuning on TALCS for both models.


\vspace{-0.25cm}
\bibliographystyle{IEEEbib}
\begingroup
\interlinepenalty=10000
\bibliography{mybibliography}
\endgroup
\end{document}